\documentclass[%
 reprint,
 amsmath,amssymb,
 aps,
pra
]{revtex4-2}

\usepackage{graphicx}
\usepackage{dcolumn}
\usepackage{bm}
\usepackage{hyperref}
\usepackage{xcolor}
\usepackage{soul}
\usepackage{xr-hyper} 

\begin{document}

\title{Demonstrating three-copy activation of genuine multipartite entanglement from a two-copy biseparable state: Climbing the activation hierarchy}

\author{Robert Stárek}
\email{starek@optics.upol.cz}
\author{Olga Leskovjanová}%
\author{Ladislav Mišta, Jr.}%
 
\affiliation{Department of Optics, Faculty of Science, Palack\'y University Olomouc, 17. listopadu 1192/12 Olomouc, Czechia}%

\date{\today}
\begin{abstract}
Quantum resources can sometimes emerge from the mere combination of states that individually lack them. Genuine multipartite entanglement (GME) exhibits this phenomenon even for identical copies of a biseparable state, giving rise to an activation hierarchy determined by the minimum number of copies required. Here, we probe the GME activation hierarchy beyond the two-copy regime on a superconducting quantum processor.
We prepare a biseparable three-qubit state that exhibits GME when three copies are combined, while any two remain biseparable.
We certify three-copy GME by directly measuring a fully decomposable entanglement witness. The biseparability of all two-copy marginals is supported by quantum state tomography and iterative state subtraction, assuming negligible correlations between copies. We further explore the activation hierarchy through four-copy measurements and tomography-based predictions for up to five copies. We also present preliminary evidence that GME activated from two copies can be compressed into a single three-qubit state. Our results show that GME activation beyond two copies is feasible with current technology and suggest a route to harnessing entanglement otherwise inaccessible at the single-copy level.
\end{abstract}
\maketitle

\section{Introduction}

The usefulness of a quantum state cannot always be assessed
in isolation. Indeed, a state that offers no advantage for
a given information-processing task may become a valuable
resource when combined with another state, a phenomenon
known as activation in quantum resource
theories~\cite{Chitambar2019}.
Early studies showed that bound entanglement can be activated
by free entanglement, enhancing teleportation fidelity in
bipartite systems~\cite{Horodecki1999} or enabling entanglement
distillation in multipartite systems~\cite{Dur2000}.
Even more strikingly, bound entangled states can activate each other
—a phenomenon sometimes termed superactivation—when combined in a tensor product~\cite{Shor2003} 
or even in a convex mixture~\cite{Dur2001}, with classical analogues 
of both mechanisms found in bound information~\cite{Prettico2011,Acin2004}.

A conceptually distinct form of activation arises when multiple
copies of a quantum state are shared among the same parties,
each holding the corresponding subsystem of every copy.
For instance, multiple copies of a bipartite state admitting
a local hidden-variable model can reveal Bell nonlocality,
either with~\cite{Peres1996} or without~\cite{Palazuelos2012}
local preprocessing.
Of particular interest in this context is genuine multipartite
entanglement (GME), a resource for quantum
networks~\cite{EppingKampermannMacchiavelloBruss2017,PivoluskaHuberMalik2018},
quantum metrology~\cite{Toth2012}, quantum error correction~\cite{Scott2004},
and measurement-based quantum
computation~\cite{RaussendorfBriegel2001,BriegelRaussendorf2001}.
A multipartite state is genuinely multipartite entangled if it
is not biseparable, i.e., if it cannot be expressed as a convex
mixture of states separable across possibly different bipartitions.
Remarkably, GME can emerge from multiple copies of a biseparable
state~\cite{Yamasaki2022}.
This is possible if and only if the state is fully
inseparable~\cite{PalazuelosDeVicente2022}, i.e., entangled
across every bipartition, a result that extends to
infinite-dimensional systems~\cite{BaksovaLeskovjanovaMistaAgudeloFriis2025}.

While full inseparability determines whether a biseparable
state is GME activatable, it does not determine how many
copies are required for activation.
For some fully inseparable biseparable states,
two copies suffice, whereas others require three or
more~\cite{Yamasaki2022}.
The minimum number of copies needed for activation thus
partitions the set of fully inseparable biseparable states into a hierarchy of
disjoint classes.
In fact, this hierarchy is unbounded, as activation may
require arbitrarily many copies~\cite{PalazuelosDeVicente2022}.

In our previous work~\cite{Starek2026}, we experimentally
demonstrated GME activation from two copies of a biseparable
three-qubit state on a trapped-ion quantum processor.
Two-copy activation was also demonstrated in a photonic
experiment involving additional local processing~\cite{Zhang2026}.
While these experiments have established the existence of
GME activation, the higher levels of the activation hierarchy
have so far remained experimentally unexplored.
The next experimental challenge is therefore to demonstrate
GME activation from three copies of a state while establishing
that two copies are still biseparable.

Climbing the activation hierarchy poses significant experimental
and computational challenges.
As illustrated by our previous experiment~\cite{Starek2026},
certifying GME with an entanglement witness can be considerably
less demanding than establishing the biseparability of the
lower-copy states.
For instance, progressing from two-copy to three-copy activation
of a three-qubit state requires assessing the biseparability
of six-qubit instead of three-qubit states.
Consequently, the number of independent real parameters in
a full tomographic reconstruction increases from $63$ to $4095$,
substantially increasing the demands on data acquisition and
numerical analysis.

In this work, we build on our previous experiment~\cite{Starek2026}
to explore GME activation beyond two copies and investigate
the limitations imposed by current quantum hardware.
Because rapidly growing sampling requirements make higher-copy
activation particularly challenging to probe with trapped ions,
we employ a noisy intermediate-scale quantum (NISQ)
superconducting processor accessed remotely via the IBM Quantum
cloud service.
This platform offers high sampling throughput, stable operation,
and convenient access to mid-circuit measurements and classical
feed-forward, albeit at the expense of more pronounced gate
and readout errors.
Using this hardware, we certify GME across three copies of
a three-qubit state and provide evidence for the biseparability
of all its two-copy marginals under the hardware-motivated
assumption of negligible inter-copy correlations.
Taken together with our previous two-copy
activation experiment, these results provide evidence for the existence
of distinct levels in the GME activation hierarchy.

All measurement data reported in this work were acquired directly
from the physical quantum processor rather than generated by
classical simulations.

The paper is organized as follows.
In Sec.~\ref{sec:gmeintro}, we review the concept of multicopy
GME activation and discuss the experimental challenges associated
with isotropic Greenberger-Horne-Zeilinger states.
Section~\ref{sec:statechoice} describes the construction and preparation of a three-qubit state tailored to
the connectivity of our quantum processor.
We then certify three-copy GME by measuring an entanglement
witness in Sec.~\ref{sec:gmever}.
In Sec.~\ref{sec:bisep}, we assess the biseparability of all
two-copy marginals using quantum state tomography and iterative
state subtraction.
Section~\ref{sec:fourcopy} explores the limits of higher-copy
activation through four-copy measurements and tomography-based
predictions for up to five copies.
Preliminary results on the compression of activated GME are
presented in Sec.~\ref{sec:compression}.
Finally, in Sec.~\ref{sec:discussion}, we summarize our findings
and discuss the experimental and computational challenges of
climbing the activation hierarchy.

\section{Multi-copy genuine multipartite entanglement activation}
\label{sec:gmeintro}

At the outset, we briefly review the concepts of quantum state separability, biseparability, and GME. We consider three qubits labeled $a$, $b$, and $c$. The multipartite entanglement properties of such a three-qubit system are typically studied with respect to the possible partitions of the qubits into two groups, referred to as bipartitions and denoted by $a|bc$, $c|ab$, and $b|ac$.

We say that a three-qubit state is separable with respect to the bipartition $a|bc$ if it can be written as
\begin{equation}
\label{eq:sepdef}
\hat{\rho}_{a|bc}^{\mathrm{sep}} = \sum_{i} p_i \hat{\rho}_a^{(i)} \otimes \hat{\rho}_{bc}^{(i)},
\end{equation}
where $\hat{\rho}_a^{(i)}$ and $\hat{\rho}_{bc}^{(i)}$ are density matrices of qubits $a$ and $bc$, respectively, and $p_i$ are probabilities. A state that cannot be written in the form~\eqref{eq:sepdef} is called \emph{entangled} with respect to the bipartition $a|bc$. Entanglement and separability with respect to the remaining two bipartitions are defined analogously using the decomposition~\eqref{eq:sepdef} upon cyclic permutation of the indices $a$, $b$, and $c$.

Separability properties with respect to different bipartitions are independent, and all possibilities are realized in practice. Among them, the most important class is that of so-called \emph{fully inseparable states}, i.e., states that are entangled with respect to all three bipartitions. However, this is not the strongest form of multipartite entanglement. That role is played by GME states which cannot be written in the form of a biseparable state
\begin{equation}
\label{eq:bisepdef}
\hat{\rho}_{abc}^{\mathrm{bisep}} = \lambda_1 \hat{\rho}_{a|bc}^{\mathrm{sep}} + \lambda_2 \hat{\rho}_{b|ac}^{\mathrm{sep}} + \lambda_3 \hat{\rho}_{c|ab}^{\mathrm{sep}},
\end{equation}
where $\lambda_i$ are probabilities.

It might seem that biseparable states are not useful for applications relying on GME. However, this is not true—at least for some of them—because, owing to the activatability of GME with multiple copies of biseparable states~\cite{Yamasaki2022, PalazuelosDeVicente2022}, it can be shown that a sufficient number of copies of a fully inseparable yet biseparable state is GME. An example of such an activatable state is the isotropic Greenberger-Horne-Zeilinger (GHZ) state 
\begin{equation}
\label{eq:ghzrho}
 \hat{\rho}_{a_i b_i c_i}^{(p)} = p |\mathrm{GHZ}\rangle\langle\mathrm{GHZ}| + (1 - p) \frac{\hat{\mathbb{I}}}{8},
\end{equation}
where $|\mathrm{GHZ}\rangle = \frac{|000\rangle + |111\rangle}{\sqrt{2}}$ and $i$ denotes the copy index ($i = 1, 2$). In particular, for
\begin{equation}
\label{eq:ghzbounds}
 \frac{\sqrt{3}}{4 + \sqrt{3}} < p \le \frac{3}{7},
\end{equation}
such a state is individually fully inseparable while remaining biseparable, yet two copies of it are collectively GME with respect to the partition $a_1a_2|b_1b_2|c_1c_2$~\cite{Yamasaki2022}. The same behavior occurs for higher copy numbers. For instance, we can have an isotropic GHZ state that is biseparable at the two-copy level, while three copies of it are GME.

Testing the biseparability of a two-copy isotropic GHZ state faces obstacles. One option is to prepare such a state directly, which requires a GME-generating operation and thus goes against the spirit of GME activation, where the aim is to obtain GME from multiple copies of a state whose preparation does not require such an operation. Alternatively, we decompose it into a mixture of product states following~\cite{GuehneSeevinck2010}, which involves $20^{N}$  pure constituents in the perfect mixture for $N$ copies, making the preparation of multiple copies increasingly demanding as the number of constituents grows exponentially with $N$.

In the following section, we construct a simpler and manifestly biseparable three-qubit state. This state is then used to demonstrate three-copy GME activation from a two-copy biseparable state.

\section{Construction of activatable state}
\label{sec:statechoice}

We start our construction by decomposing state~\eqref{eq:ghzrho} for $p = 3/7$ into a mixture of product states~\cite{GuehneSeevinck2010}. The mixture contains twelve products of a Bell state and a single-qubit state that are separable with respect to the bipartitions $a|bc$, $b|ac$, or $c|ab$, and two product states $|000\rangle$ and $|111\rangle$. We reduce this to eight terms by removing the states separable under the $b|ac$ bipartition and the two computational basis states, leaving those with Bell states prepared only on neighboring qubits. This choice is well suited to our setup, as direct entangling operations on the processor we use are limited to nearest neighbors, and entangling distant qubits incurs the overhead of SWAP operations, substantially increasing circuit depth.
Such a mixture remains biseparable at the single-copy level, yet two copies of it are already GME. A similar logic was used in~\cite{Starek2026}, but here we adopt it for three-copy GME activation. For that reason, we add an appropriate amount $q$ of white noise, decomposed into eight computational basis states. In total, the $N$-copy mixture consists of $16^{N}$ pure constituents. 

Specifically, we prepare each copy as the following three-qubit statistical mixture:
\begin{equation}
\label{eq:rho1copy}
\hat{\rho}_{abc} = \sum\limits_{i=0}^{15} w_{i} |a_{i}\rangle\langle a_{i}|
\end{equation}
consisting of the states $|a_{0\dots3}\rangle$, which are separable with respect to the partition $a|bc$, and their qubit-swapped counterparts $|a_{4\dots7}\rangle$, which are separable with respect to the partition $c|ab$,
\begin{eqnarray}
\label{eq:a0to7}
|a_{0,1}\rangle & = & |\pm\rangle_{a} \otimes |\Phi^{\pm}\rangle_{bc}, \\
|a_{2,3}\rangle & = & (\sqrt{\hat{\sigma}_z}\otimes\hat{\sigma}_z\otimes\sqrt{\hat{\sigma}_z}) |a_{0,1}\rangle, \\
|a_{4,5}\rangle & = & |\Phi^{\pm}\rangle_{ab} \otimes |\pm\rangle_{c}, \\
|a_{6,7}\rangle & = & (\sqrt{\hat{\sigma}_z}\otimes\hat{\sigma}_z\otimes\sqrt{\hat{\sigma}_z}) |a_{4,5}\rangle, 
\end{eqnarray}
where $|\pm\rangle = \frac{1}{\sqrt{2}}\left( |0\rangle \pm |1\rangle \right),$ $|\Phi^{\pm}\rangle = \frac{1}{\sqrt{2}}\left( |00\rangle \pm |11\rangle \right),$ and $\hat{\sigma}_z = |0\rangle\langle0| - |1\rangle\langle 1|$ is the Pauli Z operator.
The states $|a_j\rangle$, $j=8,\ldots,15$, are the computational basis states,
\begin{equation}
\bigl\{|a_j\rangle\bigr\}_{j=8}^{15}
=\bigl\{|000\rangle,\ldots,|111\rangle\bigr\},
\end{equation}
which together form the white-noise component.

\begin{figure}[ht]
    \centering
    \includegraphics[width=0.9\linewidth]{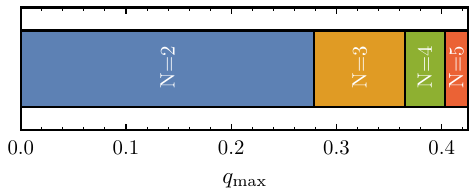}
    \caption{Threshold values of the noise parameter $q_{\max}$ of state (\ref{eq:rho1copy}) below which GME is detected by the analytical $N$-copy witness. The orange segment shows the interval of $q$ for which the two copies of state~(\ref{eq:rho1copy}) are biseparable, but three copies are already GME. As $N$ grows, the range of $q$ in which the GME is detected by the $N$-copy witness but not the $(N-1)$-copy witness shrinks rapidly.}
    \label{fig:hiearchywin}
\end{figure}

The weights of the mixture are chosen such that the state is biseparable at both the single- and two-copy levels, specifically, $w_{0\dots7}=(1-q)/8$ and $w_{8\dots15}=q/8$, with an added noise level of $\frac{4 - \sqrt{10}}{3} < q \lesssim 0.365$. While single-copy biseparability follows directly from the construction of the state, two-copy biseparability can be established by adapting the biseparable decomposition of two copies of the isotropic GHZ state introduced by Yamasaki et al.~\cite{Yamasaki2022}, with appropriately modified weights of the constituents. We checked the existence of such a decomposition by formulating a linear feasibility problem of a weighted matrix sum equal to the target matrix. The weights are then found by solving this linear problem of matrix composition, as discussed in Supplementary Material~\ref{ssec:bisep}. The resulting decomposition comprises states separable with respect to the cuts $a_1a_2|b_1b_2c_1c_2$, $c_1c_2|a_1a_2b_1b_2$, or $b_1b_2|a_1a_2c_1c_2$, where $a_i$, $b_i$, and $c_i$ denote the subsystems of the $i$-th copy.
Meanwhile, the three-copy state remains GME with respect to the partitioning $a_1a_2a_3|b_1b_2b_3|c_1c_2c_3$. Fig.~\ref{fig:hiearchywin} shows the ranges of $q$ that allow activation for larger numbers of copies. 

We initially considered preparing the first two copies using a
biseparable-by-construction recipe~\cite{Yamasaki2022}, based on the
decomposition discussed in Supplementary Material~\ref{ssec:bisep}. However, we found that it is not possible to construct a three-copy preparation recipe from the local constituents $|a_{0\dots15}\rangle$ such that every two-copy marginal remains simultaneously biseparable by construction at the recipe level, while the resulting three-copy state is GME with respect to the partition $a_1 a_2 a_3|b_1 b_2 b_3|c_1 c_2 c_3$. 

For example, one can prepare copies one and two with the
biseparable-by-construction mixture $\hat{\rho}_{12}$ and append a third copy $\hat{\rho}_{3}$, but because the single-copy mixture must include components separable across distinct bipartitions ($a|bc$ and $c|ab$) to remain fully inseparable yet biseparable, i.e., activatable, the resulting recipes for marginals $(1,3)$ and $(2,3)$ inevitably pair incompatible cuts and are no longer biseparable by construction. We discuss this limitation in detail in Supplementary Material~\ref{ssec:bisep2}.

\begin{figure}
    \centering
    \includegraphics[width=0.9\columnwidth]{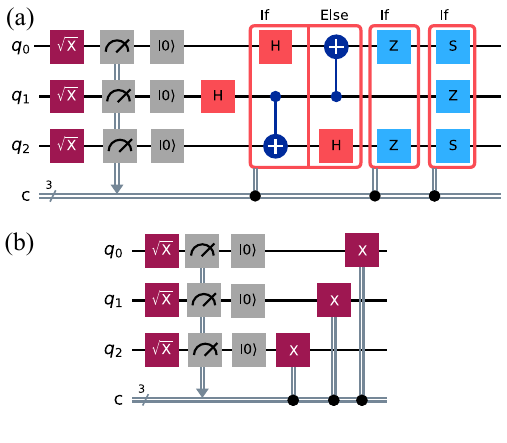}
    \caption{(a) A circuit that prepares states $|a_{0\dots7}\rangle$ with uniform probability using quantum randomness and classical control. (b) A circuit that prepares white-noise constituents $|a_{8\dots15}\rangle$ at random with uniform probability. Single lines denote qubits and double lines denote classical bits. From left to right, the boxed gate groups are controlled by the first, second, and third classical bits, respectively.}
    \label{fig:prepcirc1}
\end{figure}

Let us now describe how we prepared a single copy on the \emph{IBMQ Heron r3} (\emph{ibm\_boston})~\cite{Kim2023Utility, IBMHeronR3Docs} transmon-based quantum processor. Preparing the perfect mixture directly would require 16 separate circuits for a single copy and $16^{N}$ circuits for $N$ copies. To reduce the number of required circuits, we split the preparation into two parts, $|a_{0\dots7}\rangle$ and $|a_{8\dots15}\rangle$, and use quantum randomness and classical feed-forward to generate the corresponding mixtures directly. First, each of the three qubits is prepared in state $|+\rangle$ and measured in the computational basis, with the outcomes stored as classical bits in an auxiliary register. The qubits are then reset. To prepare the noise constituents $|a_{8\dots15}\rangle$, we use the stored classical bits to conditionally apply $\hat{\sigma}_x = |+\rangle\langle+|-|-\rangle\langle-|$ gates to flip the qubits. Although qubit resets and feed-forward of the $\hat{\sigma}_x$ operations are theoretically redundant, in practice this procedure mitigates the adverse effects of mid-circuit readout errors. Even if the readout returns a flipped value, it still correctly identifies the state that is prepared. For the entangled constituents $|a_{0\dots7}\rangle$, we apply subsequent gates controlled classically according to the stored classical bits, as shown in Fig.~\ref{fig:prepcirc1}. If we discard the classical bits encoding the particular preparation choice, the remaining data correspond to the statistical mixtures $\sum\limits_{i=0}^{7}p_i |a_i\rangle\langle a_i|$ or $\sum\limits_{i=8}^{15} p_i |a_i\rangle\langle a_i|$.

This preparation scheme is motivated by the reduced execution overhead of repeating a single circuit instead of distributing the available shots among multiple separate circuits. To prepare three copies, we repeat this block three times. Consequently, rather than running only the two preparation circuits used for a single copy, we must run all eight possible combinations of the entanglement and noise sub-circuits. 
We then combine these eight parts in a post-processing step with weights $w_j = (1-q)^{3-|j|_H} q^{|j|_H}$, where $|j|_H$ is the Hamming weight of the three-bit binary representation of $j = 0 \dots 7$, counting the copies prepared in the white-noise component, and $0 \leq q \leq 1$ is a tunable mixing parameter.

All three copies are prepared in physically separated regions of the quantum processor, with the shortest distance between them being seven edges. This physical separation is intended to suppress parasitic crosstalk between the copies. To verify this assumption, we characterized the inter-copy crosstalk using a Ramsey-$ZZ$ measurement, which revealed a $ZZ$ crosstalk period of approximately 3~ms. This timescale is two orders of magnitude longer than the actual circuit execution time and one order of magnitude longer than the qubits' typical coherence times, limiting the impact of parasitic inter-copy coupling.

\begin{figure}[ht]
    \centering
    \includegraphics[width=0.85\linewidth]{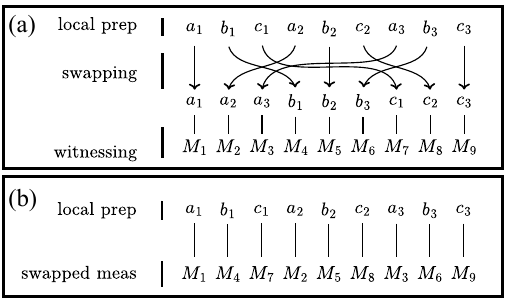}
    \caption{Instead of preparing copies locally and then swapping their qubits (a) for detection, we swap the measurements instead (b). The measurement outcomes are identical in both cases.}
    \label{fig:detswap}
\end{figure}

Although the original study~\cite{Yamasaki2022} considers qubits physically ordered in the sequence $a_{1}a_{2}a_{3}\dots{c_3}$, we retain the order of the prepared states as $a_{1}b_{1}c_{1}\dots{c_3}$ and swap the detector labels instead, as depicted in Fig.~\ref{fig:detswap}. This approach is again chosen to avoid entangling gates acting on non-neighboring qubits and thus reduce the gate errors, decoherence, and residual coupling introduced by imperfect SWAP operations.

The described approach ensures that each individual copy is biseparable by construction, in the spirit of our previous work~\cite{Starek2026}. However, it does not guarantee the biseparability of the two-copy marginals, which is required to establish GME activation from three copies. We therefore resort to quantum state tomography followed by a biseparability test.

Before addressing this question, we first verify that the overall three-copy state $\hat{\rho}_{123}$ is GME.

\section{Verification of three-copy GME}
\label{sec:gmever}

To verify three-copy GME with respect to the partition $a_1a_2a_3|b_1b_2b_3|c_1c_2c_3$, we constructed a fully decomposable witness operator to detect the expected three-copy state using the following adaptation of the SDP~\cite{Jungnitsch2011a}:

\begin{equation}\label{prog:sdp}
\begin{aligned}
& \underset{\hat{W}_3,\hat{P}_{k}}{\text{minimize}}
& & \mathrm{Tr}[\hat{W}_3 \hat{\rho}_{123}] \\
& \text{subject to}
& & \mathrm{Tr} [\hat{W}_3] = 1,\\
& & & \hat{P}_{k}\geq0,\\
& & & \hat{Q}_k = \left(\hat{W}_3 - \hat{P}_k\right)^{T_k}\geq 0,\\
& & & \textrm{for} \quad  k \in \{a_1 a_2 a_3, b_1 b_2 b_3, c_1 c_2 c_3\}.
\end{aligned}
\end{equation}

The resulting witness operator is then decomposed into 128 local observables $\hat{\Gamma}_{0\dots127}$ comprising products of Pauli operators, i.e., $\hat{W}_3 = \frac{1}{2^9}\sum\limits_{i=0}^{127} m_i \hat{\Gamma}_i$. The first 64 terms contain only products of $\hat{\sigma}_z$ and $\hat{\mathbb{I}}$ and can therefore be measured in a single measurement setting, in which all qubits are measured in the computational basis. Thus, the measurement requires 65 measurement configurations per constituent state. 
Moreover, as shown in Supplementary Material~\ref{ssec:wit}, the same data yield the two- and single-copy GME witness values for all relevant subsystems without extra measurements. Checking the necessary biseparability condition $\langle \hat{W}_2 \rangle \ge 0$ rules out values of $q$ with witnessed two-copy GME to narrow the range tested for three-copy activation, while $\langle \hat{W}_1 \rangle$ provides a single-copy consistency check.

Before running measurements using the \emph{Sampler} primitive~\cite{qiskit}, we performed a preliminary calibration to characterize the readout noise on the qubits to be typically under $1\%$. However, we report the witness values based on uncorrected data as a conservative estimate to avoid potential artifacts or unpropagated uncertainty from mitigation.

\begin{figure}[ht]
\centering
\includegraphics[width=0.999\columnwidth]{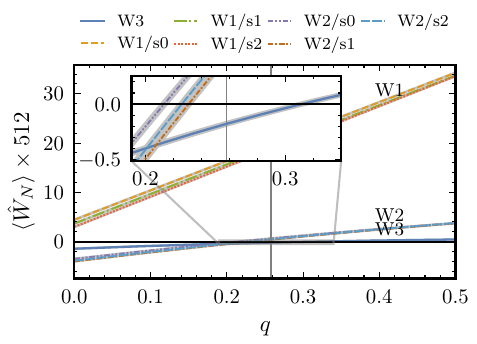}
\caption{Measurement results for testing GME in a three-copy scenario. Curves show witness values as a function of white noise weight $q$. The GME witness value at the three-copy level is highlighted by the blue curve, while the lower-level witnesses are plotted using dashed lines. The inset shows a region where the non-negative two-copy witness value cannot certify GME for any of the two-copy marginals, whereas the three-copy witness is negative, certifying GME of the full state. The grey area around the curves shows the statistical 1-$\sigma$ uncertainty. The gray vertical line shows $q = 0.258$, which we will later test for biseparability at the two-copy level.}
\label{fig:graph1}
\end{figure}

In our demonstration, we use $s=2^{14}$ shots for each of eight state groups and 65 measurement settings, giving a total shot budget of $520s$. The data are then processed using the method described in the Supplementary Material~\ref{ssec:witmeas}. The resulting witness values are depicted in Fig.~\ref{fig:graph1} as a function of the noise parameter $q$.

The statistical uncertainty is determined by approximating the multinomial distribution with a Poissonian distribution in each measured bin and is represented as 1-$\sigma$ gray bands around the witness values. This assumption slightly overestimates the noise compared to the multinomially distributed measurement outcomes, providing a conservative estimate of the statistical uncertainty.

For $q \leq 0.23$, the two-copy witness values are significantly negative, indicating that GME is activated already at the two-copy level. For $q \leq 0.30$, the three-copy witness value is significantly negative, and GME is certified at this noise level. States in the interval $0.23 < q \leq 0.30$ are therefore candidates for three-copy activation.

Furthermore, in Supplementary Material~\ref{ssec:wit}, we identify the self-repeating structure of the witness and derive an analytical $N$-copy form that reproduces the SDP solutions for $N = 1, 2, 3$. We show analytically that this witness is fully decomposable and detects the corresponding activatable isotropic GHZ states for arbitrary $N$, give an analytical formula generating its local Pauli decomposition, and show how witness data can be extrapolated to higher copy numbers.

To support a claim of three-copy GME activation, biseparability at the two-copy level is a key requirement. Because the observed non-negativity of $\langle \hat{W}_2 \rangle$ is only a necessary condition, the following section examines whether the two-copy marginals are indeed biseparable.

\section{Verification of the two-copy biseparability}
\label{sec:bisep}

With the GME of the three-copy state demonstrated, we turn our attention to determining whether some of its subsystems are already GME. Unfortunately, showing that a quantum system is not GME is a much harder problem and is generally considered to be NP-hard~\cite{Gurvits2003, Gharibian2010}. The aim of this section is to gather evidence for the biseparability of the prepared subsystems. Our strategy for tackling this problem relies on our prior knowledge of the structure of the prepared mixture.

For each three-qubit copy, we applied M3 readout-error mitigation~\cite{mthree} to the raw measured outcome histograms (using $2^{13}$ shots for each of the two preparations and 27 measurement settings), projected the resulting quasi-probability distributions onto the nearest valid probability distributions, and reconstructed the constituent density operators via maximum-likelihood estimation~\cite{Hradil2004}.

Specifically, we examined the biseparability of $\hat{\rho}_{12} = \hat{U}_2(\hat{\rho}_{a_1b_1c_1} \otimes \hat{\rho}_{a_2b_2c_2})\hat{U}_2^\dagger$, $\hat{\rho}_{23}$, and $\hat{\rho}_{13}$, where $\hat{U}_2$ is a qubit-permutation operator reordering the qubits into $a_1a_2b_1b_2c_1c_2$. We performed three-qubit tomography of the individual copies rather than six-qubit tomography of the marginals primarily for practical reasons, to bypass the following hurdles. First, the number of measurement settings scales exponentially with qubit number. Second, reconstruction complexity grows rapidly in higher-dimensional spaces. Third, the reconstruction algorithm used can introduce artifacts that produce false signatures of entanglement, as we discuss in Sec.~\ref{ssec:mleff} of Supplementary Material. Because full six-qubit tomography is resource-intensive, we performed a separate consistency check in an independent run on copies one and two across the four two-copy mixture constituents at the noise level analyzed below. Local three-qubit reconstructions extracted from the subtomograms and global six-qubit reconstructions yield log-likelihood values on the joint counts that agree within statistical uncertainty (differing by at most $\approx 0.2\sigma$) and exhibit a Hilbert-Schmidt discrepancy of order $10^{-2}$. The details are presented in Sec.~\ref{ssec:mleff} of the Supplementary Material.

Using this product-state approximation in reconstruction incorporates \emph{a priori} structural information, namely, the physical separation of the copies and the absence of entangling gates between them. Therefore, it treats two-copy marginal biseparability as conditional on negligible inter-copy correlations. While our Ramsey-$ZZ$ characterization is consistent with small static $ZZ$ coupling between copies, it does not rule out residual crosstalk, classical correlations, correlated readout/reset errors, or slow processor drift. Similarly, the independent six-qubit check verifies the reconstruction workflow in its own acquisition rather than ruling out correlations or drift during the main three-copy run. Consequently, this product-state approximation is insensitive to inter-copy quantum correlations: it cannot certify the absence of two-copy GME unconditionally, so our marginal checks should be read as evidence for the absence of GME under the stated independence assumption, isolating the role of activatable correlations within each copy.

The quality of the prepared copies is characterized by fitting the reconstructed state of the entangled constituent, prepared ideally as $\frac{1}{8}\sum_{i=0}^{7} |a_i\rangle\langle a_i|$, to the theoretical model~\eqref{eq:rho1copy}, with $w_{0}= \dots = w_{7} = (1-q)/8$ and $w_{8} = \dots = w_{15} = q/8$. We focus mainly on the entangled constituents, as they play the most significant role in the demonstration. This fitting serves two purposes: to validate our preparation and to quantify the noise already present in the prepared states. In the ideal case, the fidelity should reach its maximum at $q=0$. Copy 1 reaches a fidelity of $0.997$ for $q=0.037$, and similarly copies 2 and 3 reach fidelities of $0.995$ and $0.988$ for $q=0.039$ and $q=0.100$, respectively. We interpret this observation as the white noise that is inherently present in the prepared constituent states. This explains why the noise parameters $q$ reported in the previous sections are lower than predicted by the ideal theory.

We assumed GME activation using identical copies, while in practice the copies are rarely identical. We therefore quantify the similarity between the prepared states by calculating the infidelity between each pair of single copies, and the values for $q=0.258$ are listed in Table~\ref{tab:fids1}.

As a first step, we evaluated our two-copy witness operator for $q=0.258$. The corresponding value was non-negative, as apparent from Fig.~\ref{fig:graph1}, so we could not conclude anything about the presence of GME at the two-copy level. We then proceeded to check biseparability using the iterative subtraction method~\cite{Barreiro2010, Hofmann2014}, adapting the implementation provided in the \emph{Toqito} package~\cite{toqito} to our case. The modification consists of sequentially subtracting pure states that have a large overlap with the residuum, while alternating between states that are separable with respect to $a_1a_2|b_1b_2c_1c_2$ and $c_1c_2|a_1a_2b_1b_2$. To match the theoretical structure of the prepared state, we do not subtract the state separable with respect to the remaining cut $b_1b_2|a_1a_2c_1c_2$.
Another modification is that, at each step, we subtract only 5\% of the maximum amount allowed by positive semidefiniteness, rather than the full amount. Once the purity of the residuum falls below the threshold value of $1/63$, it lies within the separability ball around the maximally mixed state, certifying biseparability (and ruling out two-copy GME) for that reconstructed state~\cite{Barreiro2010, Hofmann2014}. All marginals passed this test for $q = 0.258$.

To evaluate the influence of statistical fluctuations, we generated 1000 bootstrap resamples by multinomially resampling the raw measured tomograms and processed each new sample the same way as the original tomogram, i.e., M3 readout-error mitigation, projection onto the nearest probability distribution, maximum-likelihood reconstruction, and iterative subtraction. At the selected noise level, $q=0.258$, 96\%, 100\%, and 100\% of the samples of $\hat{\rho}_{12}$, $\hat{\rho}_{23}$, and $\hat{\rho}_{13}$, respectively, passed the iterative subtraction test. At this noise level, the three-copy GME witness value reaches $\langle \hat{W}_3 \rangle = -(0.18 \pm 0.02)/2^{9}$. Passing this test is a conservative benchmark, given that the theoretical state with $q = 0.28$, which is biseparable but close to the boundary, did not pass the subtraction test.

\begin{figure}
    \centering
    \includegraphics[width=0.999\linewidth]{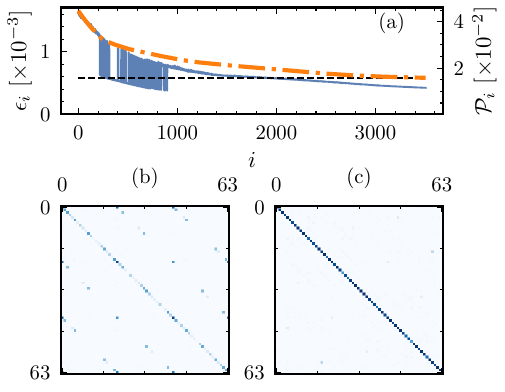}
    \caption{Iterative state subtraction for $\hat{\rho}_{12}$. (a) Decrease in purity $\mathcal{P}_i$ (orange dash-dotted line) at each step and the corresponding decrease in subtraction strength $\epsilon_i$ (blue solid line). The black dashed line indicates the purity level of $1/63$, at which the residual state reaches the separability ball around the maximally mixed state. (b) Initial matrix of $\hat{\rho}_{12}$, depicted using its modulus (white is zero, blue is maximum), and (c) the remainder after subtraction.}
    \label{fig:subtr}
\end{figure}

The evolution of state purity during the subtraction is illustrated in Fig.~\ref{fig:subtr}(a). The initial state, shown in panel (b), is successively subtracted until the residuum $\hat{\zeta}$, shown in panel (c), is close to the maximally mixed state. As discussed above, the amount of added noise is lower than the expected theoretical value of $q=0.295$, for which the theoretical state already passes the subtraction test, because each constituent already contains noise, as revealed by the quantum state tomography of individual copies.

In the resulting decomposition, the weight $\alpha$ of the residuum $\hat{\zeta}$ is on the order of $10^{-2}$, $10^{-1}$, and $10^{-1}$ for $\hat{\rho}_{12}$, $\hat{\rho}_{23}$, and $\hat{\rho}_{13}$, respectively, while the Hilbert-Schmidt distance $\|\hat{\zeta} - \hat{\mathbb{I}}/64\|_2$ lies very close to the theoretical radius of the separability ball, $1/\sqrt{63\cdot 64}$. This leaves a very small certified bound on an arbitrary fixed-decomposition perturbation,
\begin{equation*}
  \|\hat{\Delta}\|_2 \le \alpha \left(\frac{1}{\sqrt{63\cdot 64}} - \|\hat{\zeta} - \hat{\mathbb{I}}/64\|_2\right),
\end{equation*}
which is on the order of $10^{-7}$, $10^{-6}$, and $10^{-6}$ for $\hat{\rho}_{12}$, $\hat{\rho}_{23}$, and $\hat{\rho}_{13}$, respectively. Note that this bound is highly conservative, as it assumes the entire perturbation is absorbed by the residuum $\hat{\zeta}$ while keeping the subtracted biseparable components fixed. It therefore does not reflect the true distance of the marginals to the boundary of the biseparable set. Even so, it highlights an important subtlety: although the reconstructed marginals are robust enough to pass the test under our sampling statistics, certifying biseparability against arbitrary unmodeled perturbations remains delicate, since this certified margin shrinks toward zero as either the residuum approaches the ball boundary or its weight $\alpha$ decreases. This conservativeness is directly illustrated by the independent six-qubit quantum state tomography of copies one and two at $q = 0.258$ presented in Supplementary Material~\ref{ssec:mleff}. We chose this marginal as the case with the most fragile biseparability certification. We observed that although the Hilbert-Schmidt distance between the full six-qubit reconstruction and its product-state approximation reaches approximately $10^{-2}$ and exceeds the fixed-decomposition tolerances, both reconstructions as well as all corresponding 250 bootstrapped samples pass the iterative subtraction test.

Taken together, these results certify the GME at the three-copy level while providing strong evidence for the biseparability of all two-copy marginals under the assumption of independent copies. This assumption is motivated by the hardware architecture and supported by our consistency checks, narrowing the space for potential loopholes. These findings support the interpretation that we have observed three-copy GME activation. The next logical question is whether we can climb higher up the activation hierarchy, which we address in the following section.

\begin{table}
\caption{Infidelity between the individual copies for $q=0.258$.}
\label{tab:fids1}

\begin{tabular}{|l|ll|}
\hline
$(1-F) \times 10^{4}$ & $\hat{\rho}_2$ & $\hat{\rho}_3$ \\
\hline
\hline
$\hat{\rho}_{1}$ & 9 & 38 \\
$\hat{\rho}_{2}$ &    & 28 \\
\hline
\end{tabular}
\end{table}

\section{Towards four-copy activation}
\label{sec:fourcopy}

To investigate how far we can push GME activation with the NISQ device used, we performed a separate test of four-copy activation. In this demonstration, we do not rigorously investigate the biseparability of the three-copy marginals, as the associated resource requirements grow exponentially in terms of both measurement statistics and computational complexity.

\begin{figure}
\centering
\includegraphics[scale=0.9]{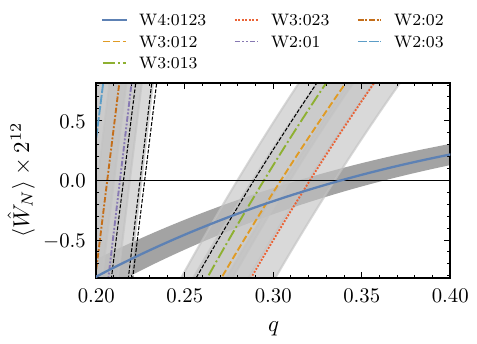}
\caption{Four-copy GME witness value as a function of the noise parameter $q$ and derived witness values of its sub-systems. Witness values of single-copy subsystems are not shown. We label only a few samples of possible sub-system choices of two- and three-copy subsystems and their respective witness values. The witness values for unlabeled subsystems are shown as black dashed lines for reference. Grey areas around the lines show 1-$\sigma$ uncertainty.}
\label{fig:four-copy-act}
\end{figure}

\begin{figure}
\centering
\includegraphics[scale=0.9]{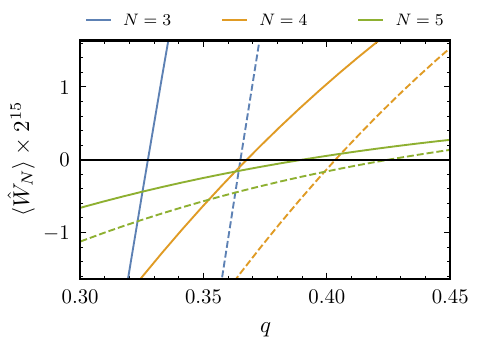}
\caption{A prediction of $N$-copy witness values for three to five copies based on quantum state tomography of a single copy. Dashed lines represent the values for the ideal state, while solid lines are based on reconstructed density matrices of the prepared states.}
\label{fig:tomo-pred}
\end{figure}

Instead, we focus on the four-copy GME witness value and the corresponding lower-order witness values for $N < 4$. We used 1024 shots per preparation and measurement configuration. The results in Fig.~\ref{fig:four-copy-act} show that we are approaching the limits imposed by the curse of dimensionality. Within the available shot budget, the statistical uncertainty increases while the activation window for exactly $N$ copies narrows rapidly, as predicted by the theoretical analysis shown in Fig.~\ref{fig:hiearchywin}. At the point where the three-copy witness value (red dotted line) crosses into positive values, the four-copy witness value (blue solid line) is still compatible with both negative and positive values. The observed trends suggest that a larger shot budget could reduce the uncertainties and potentially reveal a window in which the three-copy witness value is significantly positive while the four-copy witness value is significantly negative, thereby indicating a potential four-copy GME activation. This window is illustrated using tomographic data in Figure~\ref{fig:tomo-pred}, which shows the witness value predictions for up to five copies. These values are extrapolated from the single-copy density matrix obtained by averaging the observed three-qubit density matrices over all measured copies.

These preliminary results indicate that confirming GME activation beyond three copies is within reach of current hardware. However, rigorously confirming activation would still require a thorough error analysis of the presented tomographic predictions. Moreover, one would need to perform full multi-copy quantum state tomography and analyze its biseparability using the subtraction algorithm, which remains challenging with currently available resources. 

So far, we have investigated how GME arises when more copies are added. In the next section, we will explore the possibility of transferring the activated GME back to three qubits.

\section{Compression of activated GME}
\label{sec:compression}

A question of practical relevance is whether multi-copy activated GME can be harnessed in real-world applications. For noisy isotropic GHZ states, it was theoretically shown that multi-copy activated GME can be probabilistically compressed back into a single copy~\cite{Baksova2026}, and a recent experimental study demonstrated this procedure for two copies~\cite{Zhang2026}. Here, we investigate whether the candidate state~\eqref{eq:rho1copy} is compressible as well. 

As a first step, we theoretically examine the compression of $N$ copies into a single three-qubit GME state by applying the Hadamard map $\hat{F} = \vert{}0\rangle(\langle0\vert{}^{\otimes N})+\vert{}1\rangle(\langle1\vert{}^{\otimes N})$ to the qubit groups $a_1 a_2 \dots a_N$, $b_1 b_2 \dots b_N$, and $c_1 c_2 \dots c_N$. Applying the Hadamard map to $N$ copies of state~\eqref{eq:rho1copy} yields an X-form density matrix, to which we can apply a GME criterion~\cite{Rafsanjani2012}. The resulting condition on $q$ is
\begin{equation}
\label{eq:gmecond}
    2^N(1-q)^N > 2 + q^N,
\end{equation}
which is identical to the condition given by the analytically constructed witness in Supplementary Material~\ref{ssec:wit}.

\begin{figure}[ht]
    \centering
    \includegraphics[scale=0.8]{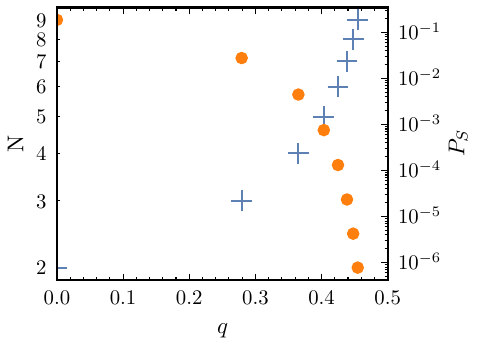}
    \caption{Minimum number of copies $N$ (left axis, blue crosses) needed to obtain a single GME copy and the corresponding success probability $P_S$ (right axis, orange dots) as functions of the noise parameter $q$.}
    \label{fig:scompress}
\end{figure}

The Hadamard map succeeds with a theoretical probability of
\begin{equation}
\label{eq:sucprob}
    P_{S} = \frac{2(2-q)^N + 2q^N + 4}{8^N}.
\end{equation}
Figure~\ref{fig:scompress} shows the rapid increase in the required number of copies and the exponential decrease in the success probability as $q$ approaches $1/2$.

As a second step, we performed a preliminary test to assess whether this effect can be observed in practice by recovering single-copy GME from two copies. Specifically for this procedure, we mapped the two copies onto neighboring regions of the heavy-hex lattice of the \emph{ibm\_boston} processor to facilitate qubit routing via SWAP gates with minimal overhead. The Hadamard map was implemented using a CNOT gate applied to each corresponding pair of mapped qubits, followed by post-selection on the measurement outcomes. We retained only outcomes $0$ for the second qubit of each pair, which indicate successful application of the Hadamard map. We then performed quantum state tomography of the resulting three-qubit state and evaluated the single-copy GME witness $\hat{W}_1$, finding a negative expectation value. We used a sampling budget of $2^{14}$ shots per preparation group and tomographic setting. For this preliminary run we did not use M3 error mitigation. The measured success probability for $q=0$ was determined as the ratio of total counts in the post-selected tomogram to the total counts in the raw tomogram and reached $P_S = 0.1819\pm0.0006$, which is below the theoretical value of $3/16 = 0.1875$, with the uncertainty determined from binomial counting statistics.

The measured single-copy GME witness value started at $-(0.19\pm0.01)/2^3$ for $q=0$ and remained negative up to $q=0.138$ with a 1-$\sigma$ error margin, i.e., $\langle \hat{W}_1 \rangle = -(0.01 \pm 0.01)/2^{3}$. This threshold is lower than the theoretical prediction of $q=0.279$, which we attribute to inherent hardware noise in the prepared state and errors arising from the SWAP operations and the compression step. The statistical uncertainties were obtained by numerically bootstrapping the post-processed tomograms and repeating the state reconstruction and witness evaluation.

As a reference, we also performed tomography of each three-qubit marginal for $q=0$ without applying the Hadamard map and verified that their witness values were positive, $(0.124\pm0.003)/{2^3}$ and $(0.086\pm0.003)/{2^3}$ for the first and second marginals, respectively. This is expected for a state that is biseparable by construction. 

These preliminary results indicate that GME compression is feasible on current NISQ devices. However, they reveal the challenges encountered when working with limited qubit connectivity. In the context of GME compression, it is no longer possible to replace physical qubit routing with detector-label swapping, because entangling gates must be applied across copies, specifically between qubits $a_1, \dots, a_N$, and similarly between $b_1, \dots, b_N$ and $c_1, \dots, c_N$. On a platform limited to nearest-neighbor connectivity, distributing qubits via SWAP operations becomes unavoidable: either each copy is prepared locally using nearest-neighbor gates, leaving corresponding qubits from different copies spatially separated, and thus requiring SWAP operations during compression, or the qubits must be swapped beforehand to enable a local compression step.

These features highlight the fact that GME activation cannot simply be interpreted as ``easy-to-get entanglement.'' Even though GME emerges collectively from multiple copies, the corresponding subsystems across copies must still be brought together to interact, which remains a nontrivial task in practice. Moreover, the scaling of the success probability poses a practical obstacle to utilizing the activated resource.

\section{Discussion and Conclusion}
\label{sec:discussion}

We have presented evidence for three-copy activation of GME
on a superconducting quantum processor.
While our previous experiment~\cite{Starek2026} established
that GME can emerge from two copies of a biseparable state,
our present results indicate that a third copy can be
indispensable for activation.
Taken together, these findings provide evidence for the
existence of distinct levels in the GME activation hierarchy.

A central challenge in determining the minimum number of copies
required for activation is the asymmetry between certifying GME
and establishing biseparability.
At $q=0.258$, the three-copy witness yielded an expectation
value approximately nine standard deviations below zero.
Under the assumption of negligible inter-copy correlations,
all three reconstructed two-copy marginals passed the
iterative subtraction test for biseparability.
This conclusion was further supported by an independent
six-qubit tomographic reconstruction of the marginal most
sensitive to sampling fluctuations.
Nevertheless, possible residual inter-copy correlations and
the limited robustness of the reconstructed decompositions
preclude unconditional certification of three-copy activation.

Several features of our approach reduce the resources required
to probe the activation hierarchy.
By simplifying the isotropic GHZ state, we reduce the number
of pure constituents per copy from 20 to 16 and restrict
entangling operations to nearest-neighbor qubits.
Although the resulting $N$-copy mixture comprises $16^N$
pure constituents, quantum randomness and classical feed-forward
allow us to prepare it using only $2^N$ distinct circuits.
Moreover, our analytical $N$-copy GME witness requires only
$O(4^N)$ measurement settings, compared with $3^{3N}$ for
full Pauli tomography.

Despite these improvements, the sampling requirements still
grow exponentially with the number of copies.
At the same time, the separation between consecutive witness
thresholds decreases rapidly with increasing $N$
(Fig.~\ref{fig:hiearchywin}).
Both effects contribute to the difficulty of resolving
four-copy activation, as illustrated by our measurements.
Tomography-based predictions for up to five copies suggest
that improved measurement statistics could help resolve
these thresholds.

Establishing the biseparability of the corresponding
lower-copy marginals, however, remains a major computational
challenge.
A promising direction for future research is to develop
certification methods that tolerate residual correlations
between copies and require only partial tomographic information.
It would also be useful to identify families of activatable
states with wider activation windows and greater robustness
to preparation and measurement errors.

Beyond detecting activated GME, we investigated whether
it can be compressed into a single three-qubit state.
For the family of states considered here, the condition
for obtaining GME via the Hadamard map coincides with
that for GME detection by our analytical $N$-copy witness.
Our preliminary two-copy demonstration supports the
feasibility of this approach on current superconducting
hardware.
Its extension to larger copy numbers is hindered by the
exponentially decreasing success probability and the need
to couple corresponding qubits across different copies.
The latter requirement competes with the spatial separation
of copies used to suppress unwanted correlations during
state preparation.

More broadly, our findings illustrate how the number of
available copies can determine the accessibility of a
quantum resource.
Developing efficient methods to certify and extract
activated GME may broaden the range of states useful
for multipartite quantum-information processing.

\begin{acknowledgments}
This research was supported by the Quantum Innovation Center (QIC) project under the Consortium Agreement for the Use of Quantum Technology Services No. UO/09/007/2025. 
O.L. and L.M. acknowledge the support of the Czech-Taiwanese collaborative project of Czech  Science Foundation   under the grant agreement 26-22242J. O.L. acknowledges support from Palack\'y University, grant No. IGA-PrF-2026-005. We thank Jan Provazník for building and maintaining the computational cluster at Palacký University, Department of Optics. 
\end{acknowledgments}

\section*{Author contribution}
All authors contributed equally to this work.

\section*{AI use disclosure}
We acknowledge the use of large language models. We used ChatGPT~6.3 and Gemini~4 Hydrogen for language editing of the manuscript, consistency checking, and literature lookup. We used Claude Sonnet~5.5 via GitHub Copilot for code documentation, refactoring, and parallelization for batch processing.

\section*{Data availability}
Scripts for controlling the quantum processor using the Qiskit SDK~\cite{qiskit}, SDP formulations in the PICOS~\cite{PICOS} framework, and processing the measured data are available in a public repository~\cite{starek_gme_activation_data}, together with the data supporting the claims of this work and snapshots of the quantum processor calibration.

\bibliography{main}

\clearpage
\onecolumngrid
\begin{center}\textbf{\large SUPPLEMENTAL MATERIAL}\end{center}
\renewcommand{\thetable}{S\arabic{table}}
\setcounter{section}{0}
\renewcommand{\thesection}{S-\Roman{section}}
\setcounter{equation}{0}
\setcounter{figure}{0}
\setcounter{table}{0}
\setcounter{page}{1}
\makeatletter
\renewcommand{\theequation}{S\arabic{equation}}
\renewcommand{\thefigure}{S\arabic{figure}}
\renewcommand{\bibnumfmt}[1]{[S#1]}
\renewcommand{\citenumfont}[1]{S#1}

\renewcommand{\theHequation}{S.\arabic{equation}}
\renewcommand{\theHfigure}{S.\arabic{figure}}
\renewcommand{\theHtable}{S.\arabic{table}}
\twocolumngrid
\makeatother

\title{Supplementary Material - Demonstrating three-copy activation of genuine multipartite entanglement from a two-copy biseparable state: Climbing the activation hierarchy}

\author{Robert Stárek}
 \email{starek@optics.upol.cz}
\author{Olga Leskovjanová}%
\author{Ladislav Mišta, Jr.}%
\affiliation{Department of Optics, Faculty of Science, Palack\'y University Olomouc, 17. listopadu 1192/12 Olomouc, Czechia}%

\date{\today}

\maketitle

\section{On biseparability-by-construction}
\label{ssec:bisep}

Our candidate state originates from the decomposition of the isotropic noisy three-qubit GHZ state,
\begin{equation}
\label{seq:ghzrho}
 \hat{\rho}_{a b c}^{(p)} = p |\mathrm{GHZ}\rangle\langle\mathrm{GHZ}| + (1 - p) \frac{\hat{\mathbb{I}}}{8},
\end{equation}
into a biseparable mixture
\begin{equation}
\label{eqs:decomp1}
    \hat{\rho}_{G1} = \sum\limits_{i=0}^{19} p_i |r_{i}\rangle\langle r_{i}|,
\end{equation}
where $p_i \geq 0$ and $\sum p_i = 1$, such that $|r_{0\dots3}\rangle$ are separable with respect to partition $a|bc$, $|r_{4\dots7}\rangle$ are separable with respect to $c|ab$, $|r_{8\dots11}\rangle$ are separable with respect to $b|ac$, and the remaining $|r_{12\dots19}\rangle$ states are fully separable. Indices $a$, $b$, and $c$ represent the individual qubits. Equation~(\ref{eqs:decomp1}) has a solution only when $p$ is sufficiently small for the noisy isotropic GHZ state to belong to the set of biseparable states. For the highest possible $p = 3/7$, the weights are $p_{0\dots12, 19} = 1/14$, and $p_{13\dots18}=0$. Clearly, the decomposition~(\ref{eqs:decomp1}) satisfies the definition of a biseparable state.

Before moving on, let us choose the first four states explicitly:
\begin{eqnarray}
\label{eq:r0to3}
|r_{0,1}\rangle & = & |\pm\rangle \otimes |\Phi^{\pm}\rangle, \\
|r_{2,3}\rangle & = & (\sqrt{\hat{\sigma}}_z\otimes\hat{\sigma}_z\otimes \sqrt{\hat{\sigma}}_z)|r_{0,1}\rangle,
\end{eqnarray}
where $\hat{\sigma}_z$ is the Pauli $Z$-operator. The states $|r_{4\dots7}\rangle$ are obtained from these four states by swapping their first and third qubits, and similarly, $|r_{8\dots11}\rangle$ are obtained by swapping the first and second qubits. The remaining eight states $|r_{12\dots19}\rangle$ are computational basis states $|000\rangle, \dots, |111\rangle$. Let us denote the set of these states as the union of subsets $\mathcal{R} = \mathcal{R}_{a|bc} \cup \mathcal{R}_{b|ac} \cup \mathcal{R}_{c|ab} \cup \mathcal{R}_{a|b|c}$, categorized according to the separability of their members. 

Our candidate state is obtained from this set by setting $p_{8\dots11} = 0$, with the motivation of reducing the number of pure-state preparations required for $N$ copies from $20^N$ to $16^N$. Note that the states $|a_i\rangle$ from the main text belong to the subset of $\mathcal{R}$, $|a_{0\dots7}\rangle = |r_{0\dots7}\rangle$, $|a_{8\dots15}\rangle = |r_{12\dots19}\rangle$.

In the $N$-copy scenario, we denote the subsystems of the $i$-th copy by $a_i, b_i, c_i$, and arrange these subsystems as
$a_1 \dots a_N b_1 \dots b_N \dots c_1 \dots c_N$.
The system of these multiple copies can then become \emph{GME with respect to the partition} $a_1 \dots a_N|b_1 \dots b_N|c_1 \dots c_N$. We denote this partition by $\mathbb{P}$.

Having established this setting, we can provide a new perspective on the biseparable decomposition of a two-copy state presented in~\cite{Yamasaki2022}. There, the two-copy state is constructed by initially mixing two- or four-qubit product states and mapping them to six-qubit states using a number of isometries, such that the resulting constituent states contain no entanglement across the partitions defined by $\mathbb{P}$. Each constituent can be written as
\begin{equation}
\hat{R}_{ij} = \hat{U}_2 (\hat{r}_{i} \otimes \hat{r}_{j}) \hat{U}_2^{\dagger},    
\end{equation}
where $\hat{U}_N$ is a unitary operator that permutes the qubits in the $N$-copy system from the order $a_1b_1c_1 \dots a_Nb_Nc_N$ to $a_1 \dots a_N b_1 \dots b_N c_1 \dots c_N$, and $\hat{r}_{i} = |r_i\rangle\langle r_i|$ with $|r_i\rangle \in \mathcal{R}$. 

Further insight into this construction can be obtained by analyzing the weights $p_{ij}$ of the mixture:
\begin{equation}
\label{eqs:decomp2}
    \hat{\rho}_{G2} = \sum\limits_{i,j=0}^{19} p_{ij} \hat{R}_{ij}.
\end{equation}

Naturally, for every nonzero $p_{ij}$ in the decomposition~\cite{Yamasaki2022}, $\hat{R}_{ij}$ is separable with respect to at least one of the partitions $a_1a_2|b_1b_2c_1c_2$, $b_1b_2|a_1a_2c_1c_2$, and $c_1c_2|a_1a_2b_1b_2$. The key observation is that, for every $p_{ij} > 0$, the corresponding constituents belong to the set of states such that $|r_{i}\rangle \in \mathcal{R}_k$ and $|r_{j}\rangle \in \mathcal{R}_l$ which satisfy
\begin{equation}
\label{seq:cnd1}
    (l = k) \lor (l = a|b|c) \lor (k = a|b|c).
\end{equation}
This condition ensures that each constituent $\hat{R}_{ij}$ with nonzero weight is separable across at least one of the three bipartitions of the composite system. Thus, the mixture~(\ref{eqs:decomp2}) is clearly biseparable with respect to $\mathbb{P}$. 

The weights $p_{ij}$ are obtained for $\hat{U} \hat{\rho}_{abc}^{\otimes 2} \hat{U}^{\dagger}$ by solving the following linear optimization problem:
\begin{equation}
\label{seq:lpweight}
\begin{aligned}
& \underset{p_{ij}}{\text{minimize}}
&  & \left\|\sum\limits_{i,j=0}^{19} p_{ij} \hat{R}_{ij} - \hat{U} \hat{\rho}_{abc}^{\otimes 2} \hat{U}^{\dagger}\right\|_{1}\\
& \text{subject to}
& &  p_{ij} \geq 0\\
& &  & \sum_{i,j=0}^{19} p_{ij} = 1,\\
\end{aligned}
\end{equation}
where $p_{ij}=0$ if they break condition~(\ref{seq:cnd1}) and $\| \cdot \|_1$ denotes the entrywise $\ell_1$ norm.
The code with explicit weights of the decomposition is provided in the public repository with code and data~\cite{starek_gme_activation_data}.

We note that we cannot decompose matrix $p_{ij}$ as a vector outer product $ p_i p_j$, therefore classical correlations between the two copies are needed to construct such a biseparable-by-construction state.

\section{Limitations of a constituent-wise biseparable preparation strategy}
\label{ssec:bisep2}

In the two-copy case, the mixture~(\ref{eqs:decomp2}) provides a preparation recipe from $\mathcal{R}$ that is biseparable by construction: every term $\hat{R}_{ij}$ with $p_{ij} > 0$ obeys condition~(\ref{seq:cnd1}) and thus contains no entanglement across $\mathbb{P}$. A natural question for three-copy activation is whether we can construct a three-copy mixture
\begin{equation}
\label{seq:decomp3}
    \hat{\rho}_{G3} = \sum\limits_{i,j,k=0}^{19} p_{ijk} \hat{R}_{ijk},
\end{equation}
with $\hat{R}_{ijk} = \hat{U}_3 (\hat{r}_i \otimes \hat{r}_j \otimes \hat{r}_k)\hat{U}_3^\dagger$ and $|r_i\rangle \in \mathcal{R}_l$, $|r_j\rangle \in \mathcal{R}_m$,
$|r_k\rangle \in \mathcal{R}_n$, that is three-copy $\mathbb{P}$-GME while remaining biseparable by construction \emph{at the recipe level} for whichever two-copy marginal we select by discarding one copy.

This is stronger than merely requiring each reduced density matrix $\mathrm{Tr}_{k'}(\hat{\rho}_{G3})$ to admit some biseparable decomposition of the form~(\ref{eqs:decomp2}) after re-weighting. $\hat{\rho}_{abc}^{\otimes 3}$ already satisfies this decomposition for $q \geq 0.279$, because linear dependencies among the operators $ \hat{R}_{ij}$ allow incompatible product weights $p_i p_j p_k$ to be re-expressed via Eq.~(\ref{seq:lpweight}). Instead, requiring the \emph{same} prescription $p_{ijk}$ to obey condition~(\ref{seq:cnd1}) on every two-copy marginal means that the marginal weights $\sum_k p_{ijk}$, $\sum_i p_{ijk}$, and $\sum_j p_{ijk}$ must vanish on all incompatible pairs. Because $p_{ijk} \geq 0$, this forces every triple $(i,j,k)$ with $p_{ijk} > 0$ to satisfy all three pairwise constraints simultaneously:
\begin{equation}
\label{seq:cnd2}
\begin{aligned}
    \left[(l = m) \lor (l = a|b|c) \lor (m = a|b|c)\right] & \land \\
    \left[(m = n) \lor (m = a|b|c) \lor (n = a|b|c)\right] & \land \\
    \left[(l = n) \lor (l = a|b|c) \lor (n = a|b|c)\right].
\end{aligned}
\end{equation}

While one can satisfy this requirement for a subset of marginals without making the full state biseparable, e.g., $(l,m,n) = (a|b|c,\, a|bc,\, c|ab)$
leaves marginals $(1,2)$ and $(1,3)$ biseparable by construction while breaking $(2,3)$, enforcing Eq.~(\ref{seq:cnd2}) across \emph{all} pairs simultaneously is impossible for any three-copy GME state. Indeed, Eq.~(\ref{seq:cnd2}) forbids any two copies from belonging to distinct bipartite subsets among
$\mathcal{R}_{a|bc}$, $\mathcal{R}_{c|ab}$, and $\mathcal{R}_{b|ac}$. Therefore, every allowed triple $(l,m,n)$ either contains only fully separable states ($\mathcal{R}_{a|b|c}$), or contains states from $\mathcal{R}_{a|b|c}$ together with at most one fixed cut $X \in \{a|bc, c|ab, b|ac\}$. Since every state in $\mathcal{R}_{a|b|c}$ is also separable across $X$, each individual constituent $\hat{R}_{ijk}$ is itself separable across the corresponding three-copy bipartition (e.g., $a_1a_2a_3|b_1b_2b_3c_1c_2c_3$ when $X = a|bc$).

Consequently, any convex mixture~(\ref{seq:decomp3}) obeying
condition~(\ref{seq:cnd2}) is automatically biseparable with respect to $\mathbb{P}$, and cannot exhibit three-copy GME, not only for the isotropic GHZ state, but for any target state and witness (and the same holds directly for any number of copies $N \geq 3$). Thus, a three-copy activatable state built from $\mathcal{R}$ can exhibit biseparable two-copy marginals only at the state level, through mixtures containing conflicting cuts such as
$(a|bc,\, c|ab,\, b|ac)$, rather than through a single constituent-wise biseparable preparation recipe.

\section{Analytical form of $N$-copy witness operator}
\label{ssec:wit}

Here we provide analytical expressions for $\hat{W}_{N}$ and its decomposition into $\hat{P}_{k}$ and $\hat{Q}_{k}^{T_k}$ that satisfy the solution of our SDP program for finding the witness and its extension to a higher number of copies.

In what follows, we denote the binary representation of an integer by the prefix $\mathrm{b}$; for example, $\mathrm{b}110$ is a binary representation of decimal number 6. Let us define the generating set of indices used to determine the non-zero diagonal elements of our witness operator in the computational basis:
\begin{equation}
    \mathcal{E}_D = \{ \mathrm{b}001, \mathrm{b}010, \mathrm{b}100 \} .
\end{equation}
Similarly, for the anti-diagonal elements:
\begin{equation}
    \mathcal{E}_A = \{ \mathrm{b}000 \} .
\end{equation}
For the $\hat{P}_k$ matrix, we also introduce a $k$-reduced set $\mathcal{E}_{Dk}$, which is obtained from $\mathcal{E}_D$ by discarding its $k$-th element. We additionally introduce a generating operation $G$, defined as
\begin{equation}
G(\mathcal{A}) = \bigcup\limits_{i\in\mathcal{A}} \{i, \neg i \}^{\otimes N},
\end{equation}
where $\neg i$ denotes the bit-flipped integer $i$, e.g. $\neg \mathrm{b}001 = \mathrm{b}110$, and $\mathcal{B}^{\otimes N}$ denotes the set of all Cartesian products of $N$ copies of the set $\mathcal{B}$. For example, $\{\mathrm{b}000, \mathrm{b}111 \}^{\otimes 2} = \{ \mathrm{b}000000, \mathrm{b}000111, \mathrm{b}111000, \mathrm{b}111111  \}$.

The $N$-copy $\mathbb{P}$-GME witness operator is then defined as
\begin{equation}
\hat{W}'_{N} = w\left[ \sum_{i \in G(\mathcal{E}_D)} |i\rangle\langle i| - \sum_{i \in G(\mathcal{E}_A)} |i\rangle\langle 2^{3N} - 1 - i|\right],
\end{equation}
where $w = 1/(3 \cdot 2^{N})$. Using the single-copy three-bit bitwise negation $\neg i = 7 - i$, this can be written compactly as
\begin{equation}
\label{seq:compactwit}
\begin{array}{ll}
\frac{\hat{W}'_{N}}{w} =& \sum_{i=1, 2, 4} \bigl(|i\rangle\langle i| + |\neg i\rangle\langle \neg i|\bigr)^{\otimes N}\\ 
& - \left(\sum_{i=0,7}|i\rangle\langle\neg i|\right)^{\otimes N}.
\end{array}
\end{equation}
The witness $\hat{W}'_N$ is decomposable with respect to each bipartition $k$ of $\mathbb{P}$ as $\hat{W}'_N = \hat{P}_{k} + \hat{Q}_k^{T_k}$, where $k = 1, 2, 3$ labels the subsystem corresponding to the $(k-1)$th least significant bit of each three-qubit copy (i.e., the $c$, $b$, and $a$ groups in standard $|abc\rangle$ ordering). Specifically, letting $G(\mathcal{E}_{Dk})$ collect the diagonal terms from the two families with $i \neq 2^{k-1}$, we define
\begin{equation}
\begin{aligned}
\hat{P}_{k} & =\frac{w}{2} \sum\limits_{i \in G(\mathcal{E}_{Dk})} |i\rangle\langle i| \\
  & = \frac{w}{2} \sum\limits_{i=1}^{3} (1 - \delta_{ik})\bigl(|2^{i-1}\rangle\langle 2^{i-1}| + 
|\neg 2^{i-1}\rangle\langle \neg 2^{i-1}|\bigr)^{\otimes N},
\end{aligned}
\end{equation}
where $\delta_{ik}$ is the Kronecker delta, and $\hat{Q}_k = (\hat{W}'_N - \hat{P}_{k})^{T_k}$. Both $\hat{P}_k$ and $\hat{Q}_k$ are Hermitian, and $\hat{P}_k \succeq 0$ follows directly because $w > 0$ and all terms in $\hat{P}_k$ are positive and diagonal.

To verify $\hat{Q}_k \succeq 0$, we use the fact that partial transposition leaves diagonal terms unchanged and distributes across copies. On a single copy, transposing the qubit at bit position $k-1$ gives $(|0\rangle\langle 7| + |7\rangle\langle 0|)^{t_k} = |2^{k-1}\rangle\langle \neg 2^{k-1}| + |\neg 2^{k-1}\rangle\langle 2^{k-1}|$, yielding
\begin{equation}
\label{seq:qkpt1}
\begin{aligned}
\frac{2\hat{Q}_k}{w} &=
 \sum_{i=1}^{3} (1-\delta_{ik})\bigl(|2^{i-1}\rangle\langle 2^{i-1}| + |\neg 2^{i-1}\rangle\langle \neg 2^{i-1}|\bigr)^{\otimes N} \\
 &\quad + 2\Bigl[\bigl(|2^{k-1}\rangle\langle 2^{k-1}| + |\neg 2^{k-1}\rangle\langle \neg 2^{k-1}|\bigr)^{\otimes N} \\
 &\quad\qquad - \bigl(|2^{k-1}\rangle\langle \neg 2^{k-1}| + |\neg 2^{k-1}\rangle\langle 2^{k-1}|\bigr)^{\otimes N}\Bigr].
\end{aligned}
\end{equation}
The bracketed operator acts strictly on the $2^N$-dimensional subspace $\operatorname{span}\{|2^{k-1}\rangle, |\neg 2^{k-1}\rangle\}^{\otimes N}$. Because $|2^{k-1}\rangle$ and $|\neg 2^{k-1}\rangle$ are orthonormal, relabeling $|2^{k-1}\rangle \mapsto |0\rangle$ and $|\neg 2^{k-1}\rangle \mapsto |1\rangle$ on each copy is a unitary equivalence that maps this block to
\begin{equation*}
\bigl(|0\rangle\langle 0| + |1\rangle\langle 1|\bigr)^{\otimes N} - \bigl(|0\rangle\langle 1| + |1\rangle\langle 0|\bigr)^{\otimes N} = \hat{\mathbb{I}}^{\otimes N} - \hat{\sigma}_x^{\otimes N}.
\end{equation*}
Since $\hat{\sigma}_x$ has eigenvalues $\pm 1$, the eigenvalues of $\hat{\sigma}_x^{\otimes N}$ also lie in $\{\pm 1\}$, so all eigenvalues of $\hat{\mathbb{I}}^{\otimes N} - \hat{\sigma}_x^{\otimes N}$ lie in $\{0, 2\}$. The remaining terms in Eq.~\eqref{seq:qkpt1} are positive and diagonal and act on mutually orthogonal subspaces $\operatorname{span}\{|2^{i-1}\rangle, |\neg 2^{i-1}\rangle\}^{\otimes N}$ ($i \neq k$), so they cannot introduce negative eigenvalues. With $w > 0$, it follows that $\hat{Q}_{k} \succeq 0$ for each $k \in \{1, 2, 3\}$.

Further, one can show that $\mathrm{Tr}(\hat{W}'_N)=1$, and
\begin{equation}
    \mathrm{Tr}\left[\hat{W}'_N \cdot \left(\hat{\rho}_{abc}^{(p)}\right)^{\otimes N}\right] = w\left[\frac{3(1-p)^N}{2^{2N}} - p^N\right],
\end{equation} 
which is negative when $(4p)^N > 3(1-p)^N$ in accordance with~\cite{Yamasaki2022}.
We then consider $N$ copies of our simplified state $\hat{\rho}_{abc}$ (Eq. 5 of the main text) and from the condition
\begin{equation}
    \mathrm{Tr}[\hat{\rho}_{abc}^{\otimes N} \hat{W}'_{N}] <0
\end{equation}
we extract the following condition on parameter $q$ for which the witness detects GME
\begin{equation}
\label{seq:gmecond}
    2^N(1-q)^N > 2 + q^N.
\end{equation}

The final step is to account for the swapping operation, since $\hat{W}'_N$ was defined for the unswapped state, whereas canonically we would like to obtain a witness operator for the swapped version. This can be achieved simply by applying the same swapping operator to the witness,
$$\hat{W}_N = \hat{U}_N \hat{W}'_N \hat{U}^{\dagger}_N.$$
We note that this operator coincides with the ones obtained by solving the SDP program for $N = 1, 2, 3.$ This operator detects our candidate states as well as noisy isotropic GHZ states. For greater number of copies, up to six, we have successfully tested the properties specified in the SDP program along with the negativity for the target state.

The operator $\hat{W}'_N$ can be expanded into a series of local measurements as 
\begin{equation}
    \hat{W}'_N = \frac{1}{2^{3N}}\sum\limits_{i'=0}^{4^{3N}-1} m'_{i'}\hat{\Gamma}_{i'},
\end{equation}
with coefficients $m'_{i'} = \mathrm{Tr}[\hat{W}'_N \hat{\Gamma}_{i'}]$, and $\hat{\Gamma}_{i'}$ being a Kronecker products of $3N$ Pauli operators. Here, it is natural to write index $i'$ using base-4 representation. Then, one can write $\hat{\Gamma}_{i'} = \hat{\sigma}_{i'(0)} \otimes \hat{\sigma}_{i'(1)} \otimes \dots \otimes \hat{\sigma}_{i'(3N-1)}$ and index $i'(j)$ denotes the $j$-th most significant digit in the base-4 representation of index $i'$. Here we particularly choose that digits 0, 1, 2, and 3 represent $\hat{\mathbb{I}}$, $\hat{\sigma}_z$, $\hat{\sigma}_x$, and $\hat{\sigma}_y$, respectively.  The sum contains $2 \cdot 4^N$ nonzero terms that are denoted as $m_i\hat{\Gamma}_i $ in the main text with index $i$ labeling the $i$-th nonzero element.

When we arrange these elements in a table with rows ordered by ascending $i'$, we can see the fractal-like structure of such a decomposition. The structure is generated by arranging elements $A, B$ into a template matrix
\begin{equation}
T_1(A,B)=  \left(\begin{array}{lll}
A & A & A \\
A & B & B \\
B & A & B \\
B & B & A
\end{array}\right).
\end{equation}
For $N=1$, the measurement table is formed by row-wise concatenation of two templates, $T_1(\mathbb{I}, \sigma_z)$ and $T_1(\sigma_x, \sigma_y)$. The $i$-th row of the table determines $i$-th non-zero measurement operator $\hat{\Gamma}$, with coefficients $m_0 = 1$, $m_{1\dots4}=-1/3$, and $m_{5\dots7}=1/3$.

Going from $N=1$ to $N=2$ we again row-concatenate two template matrices $T_2(\mathbb{I}, \sigma_z)$ and $T_2(\sigma_x,\sigma_y)$ filled with block elements in such a way,
\begin{equation}
T_2(A,B) = \left(\begin{array}{llll}
(A) & (A) & (A) & T_1(A, B) \\
(A) & (B) & (B) & T_1(A, B)\\
(B) & (A) & (B) & T_1(A, B)\\
(B) & (B) & (A) & T_1(A, B)
\end{array}\right),
\end{equation}
where $(A)$, $(B)$ are $4 \times 1$ blocks filled with $A$ and $B$, respectively. In this manner one can continue:

\begin{equation}
T_{N}(A,B) = \left(\begin{array}{llll}
(A) & (A) & (A) & T_{N-1}(A, B) \\
(A) & (B) & (B) & T_{N-1}(A, B)\\
(B) & (A) & (B) & T_{N-1}(A, B)\\
(B) & (B) & (A) & T_{N-1}(A, B)\\
\end{array}\right),
\end{equation}
where $(A)$ is a $4^{N-1} \times 1$ block filled with $A$ and similarly for $B$, and the template matrix has $4^N$ rows and $3N$ columns. 

In total, the $N$-copy measurement table contains $2 \cdot 4^{N}$ elements. Moreover, the first $4^{N}$ elements contain only combinations of $\hat{\sigma}_z$ and $\hat{\mathbb{I}}$, therefore it can be measured using a single measurement setting with all qubits being measured in computational basis. Therefore, there are $4^{N}+1$ unique measurement settings needed to measure the witness, in contrast to full Pauli tomography which would require measuring in $3^{3N}$ settings.

The corresponding coefficients $m_i$ for the first half of the measurement table can be calculated by unraveling the underlying tensor structure as
\begin{equation}
    \hat{m} = -\frac{1}{3} + \frac{4}{3}\hat{t}_N,
\end{equation}
where $\hat{t}_1 = (1,0,0,0)$ and higher $\hat{t}_N$ can be constructed by composing a higher tensor out of four preceding tensors $\hat{t}_{N-1}$ permuted along their last axis with these permutations (0,1,2,3), (1,0,3,2), (2,3,0,1), and (3,2,1,0). 

The coefficients for the second part are constructed by unraveling $N$-fold outer product $(-1)^{N+1}(\vec{u}^{\otimes_o N})\frac{1}{3}$ of vector $\vec{u}=(-1,1,1,1)$. We have numerically verified that the described structure recreates the operators for $N=1\dots4$. Note that this decomposition is created for the unswapped witness. To adapt this scheme to create a witness detecting the swapped state, one can first create the unswapped version of the table and swap the columns accordingly.

Moreover, due to the self-repeating structure, data to determine $\hat{W}'_N$ already contains data needed to determine each lower-order witness value from $\hat{W}'_{N-1}$ to $\hat{W}'_1$ for all lower-copy subsystems. The relevant data can be selected as subsets of lines in the measurement table and marginalizing the measurement outcomes over qubits that are not used.

As an example, assume that we have measured $\langle \hat{W}'_3 \rangle$ using the Pauli decomposition described above, yielding $2 \cdot 4^3 = 128$ measurement terms split into two $64$-term halves generated by $T_3(\hat{\mathbb{I}}, \hat{\sigma}_z)$ and $T_3(\hat{\sigma}_x, \hat{\sigma}_y)$. Because both halves share the same recursive template structure, the index rules for extracting lower-order witness terms are identical for both; we therefore illustrate the procedure on a single half. Within either $64$-term half, we represent each row index as a three-digit base-four number (denoted by the prefix $\mathrm{q}$) $\mathrm{q}ijk$ with $i, j, k \in \{0, 1, 2, 3\}$, where $i$, $j$, and $k$ select the $T_1(A,B)$ row applied to copies 1, 2, and 3, respectively. For the two-copy subsystem obtained by discarding the third copy, a target term labeled by $\mathrm{q}i_0 j_0$ corresponds to the four rows $\mathrm{q}i_0 j_0 k$ ($k = 0, \dots, 3$), all of which measure the same Pauli string on copies 1 and 2. More generally, the rows associated with a lower-order term on any subset of copies are obtained by fixing the digits of the retained copies and letting the remaining digits run over all values in $\{0, \dots, 3\}$; for instance, the single-copy term $\mathrm{q}j_0$ on the second copy selects the $16$ rows $\mathrm{q}ij_0k$ with $\mathrm{q}ik \in \{\mathrm{q}00, \dots, \mathrm{q}33\}$. For each selected row, marginalizing the three-copy measurement outcomes over the discarded qubits yields an estimate of the same lower-order Pauli observable. Averaging these estimates over the unfixed digits (or equivalently pooling the marginalized counts across distinct measurement settings) gives the expectation value of the target term. Combining these extracted expectation values using the corresponding lower-order witness coefficients and normalization ($1/2^{3M}$ for $M$ retained copies) yields the subwitness expectation value $\langle \hat{W}'_M \rangle$.

Finally, data from a witness measurement of a single copy can be extrapolated, assuming identical copies, to predict the witness values for more copies. Thanks to the tensor product structure of the witness decomposition, we see that 
$$
\mathrm{Tr} [ (\hat{\rho}_1 \otimes \hat{\rho}_2) \cdot (\hat{\Gamma}_1 \otimes \hat{\Gamma}_2) ] = \mathrm{Tr} [\hat{\rho}_1 \hat{\Gamma}_1 ] \cdot \mathrm{Tr} [\hat{\rho}_2 \hat{\Gamma}_2 ],
$$
and consequently the vector of $N$-copy expectation values $\vec{e}_{N}$ can be extrapolated from a vector of single-copy expectation values $\vec{e}_1$. For example, element $e_{XXX\,YXY}$ of $\vec{e}_2$ is obtained as $e_{XXX} \cdot e_{YXY}$, both belonging to $\vec{e}_1$. In this way, one can build up the extrapolated expectation value vector.

\section{Extraction of expectation value from data}
\label{ssec:witmeas}

We acquired data using the Qiskit \emph{Sampler} primitive. For each measurement $\hat{\Gamma}_i$ and preparation $\hat{\rho}_j$, we obtain $S$ shots multinomially distributed across $2^{3N}$ outcome bins, yielding counts $c_{ijk}$ with $k = 0, \dots, 2^{3N}-1$. 

The witness expectation value is computed using the witness coefficients $m_i$ as
\begin{equation}
  \langle \hat{W}' \rangle = \frac{1}{2^{3N}S } \left[ \sum_{ijk} w_j m_i h_{ik} c_{ijk} \right],
\end{equation}
where $w_j$ is the weight of $\hat{\rho}_j$ in the mixture, $m_i$ is the witness coefficient defined in the previous section, and $h_{ik}$ are the elements of the $3N$-fold Kronecker product
\begin{equation*}
  \vec{h}_{i} = \bigotimes_{\mu=0}^{3N-1} \vec{v}_{s_i(\mu)},
\end{equation*}
built from $\vec{v}_{0} = (1,1)$ and $\vec{v}_{s_i(\mu)>0} = (1,-1)$, where $s_i(\mu) \in \{0,1,2,3\}$ encodes the Pauli operator ($0$ for $\hat{\mathbb{I}}$, and $1,2,3$ for $\hat{\sigma}_z,\hat{\sigma}_x,\hat{\sigma}_y$) acting on qubit $\mu$ in the $i$th witness measurement term. The indices $i$, $j$, and $k$ run from $0$ to $2 \cdot 4^N - 1$, from $0$ to $2^N - 1$, and from $0$ to $2^{3N} - 1$, respectively.

Because the first $4^N$ witness terms are all measured in the $Z$ basis, we combine these terms ($i = 0, \dots, 4^N - 1$) into a single measurement setting ($i' = 0$), reuse the corresponding counts $c_{0jk}$ for all $i < 4^N$, and rewrite the witness expectation value as
\begin{equation}
  \langle \hat{W}' \rangle = \frac{1}{2^{3N} S} \sum_{i'jk} w_j \eta_{i'k} c_{i'jk},
\end{equation}
where
\begin{equation}
  \eta_{i'k} = \begin{cases}
    \eta_{0k} & \text{for } i' = 0, \\
    m_{4^N - 1 + i'} h_{(4^N - 1 + i')k} & \text{for } i' = 1, \dots, 4^N\,,
  \end{cases}
\end{equation}
with $\eta_{0k} = \sum_{i=0}^{4^N - 1} m_i h_{ik}$. All indices span the same ranges as before, except for $i' = 0, \dots, 4^N$, reflecting the reduced number of measurement settings. Because the full witness measurement table contains no identity operators in rows $i \geq 4^N$, the values $h_{(4^N-1 + i')k}$ are identical for all $i' \geq 1$ and can be calculated once as ${(-1)}^{|k|_H}$, where $|k|_H$ denotes the Hamming weight of $k$.

Although the counts follow a multinomial distribution, we approximate them as independent Poisson variables, yielding a conservative estimate that slightly overestimates the statistical uncertainty. Under this approximation (and replacing the Poisson means with the observed counts $c_{i'jk}$), the variance becomes
\begin{equation}
  \operatorname{var}\langle \hat{W}' \rangle = \frac{1}{2^{6N} S^2} \sum_{i'jk} w_j^2 \eta_{i'k}^2 c_{i'jk}.
\end{equation}

We verified the validity of this approximation using Monte Carlo simulations for both ideal and experimental states under the shot counts used in our experiments, finding that it only negligibly overestimates the variance.

\section{Effect of quantum state reconstruction on biseparability detection}
\label{ssec:mleff}
This section is dedicated to illustrating the effects of maximum likelihood quantum state reconstruction~\cite{Hradil2004} used on finite-sampled tomographic data from the perspective of separability testing. We aim to illustrate how statistical noise results in apparent, but false, entanglement or non-separability.

\begin{figure}[ht]
    \centering
    \includegraphics[width=0.9\linewidth]{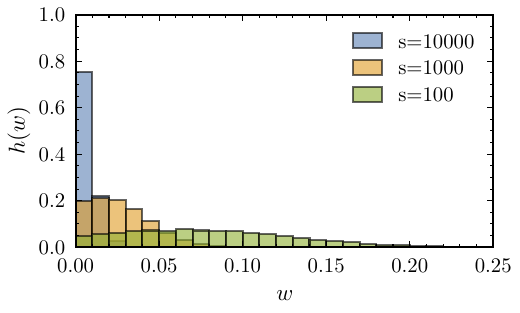}
    \caption{Histogram $h(w)$ of white noise fraction $w$ needed to be mixed into the reconstructed state to pass the PPT test. The original true state was a random pure product state. As number of shots $s$ grows, the distribution shifts towards zero and its variance reduces.}
    \label{fig:mlef1}
\end{figure}

We start with a two-qubit toy example. We choose a true product state $|a\rangle \otimes |b\rangle$, with $|a\rangle$ and $|b\rangle$ being Haar-random pure states. This state lies at the edge of the set of separable states. We then simulate Pauli tomography with $s$ shots per projection. The counts in each projection are sampled from Poissonian distribution and the obtained tomogram is reconstructed using maximum likelihood algorithm. We then investigate how large a fraction $w$ of white noise we need to add to the state to pass the PPT test with numerical tolerance of $10^{-6}$. We choose 200 random states and for each we draw 200 tomograms and this is repeated for $s=100$, 1~000, and 10~000 shots. Figure~\ref{fig:mlef1} shows that the required $w$ decreases with growing $s$ and the distribution of $w$ also narrows as $s$ grows. This can be intuitively understood in the following way. We picture the true state as a point lying on separable state boundary and the ensemble of reconstructed state as point cloud scattered around that point. As we increase $s$, the cloud shrinks towards the true state. The fraction $w$ required to pass the PPT test effectively describes how much we need to shift the point cloud inside the set of separable states. The $w$ can be then understood as thickness of uncertainty shell around the boundary of separable state set where it is difficult to decide whether state is separable or not, even with suitable criteria at hand.

\begin{figure}[ht]
    \centering
    \includegraphics[width=0.9\linewidth]{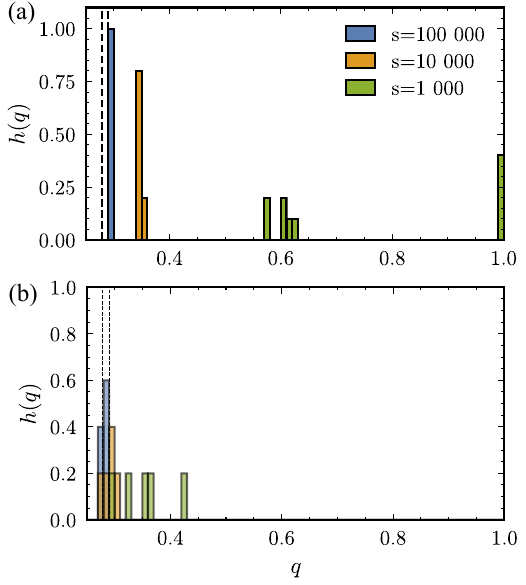}
    \caption{(a) Histogram $h(q)$ of noise mixing factor $q$ required to pass the iterative subtraction biseparability test. Choice of $q=1$ means that we kept only noise terms or that the subtraction test failed regardless of $q$ choice. The theoretical two-copy density operator is biseparable for $q \geq 0.279$ and passes the iterative subtraction test for $q \gtrapprox 0.29$, these levels are highlighted by the dashed vertical lines. As number of shots $s$ grows, the distribution shifts towards the theoretical value and narrows. Full six-qubit tomography is used for state reconstruction. (b) Same as (a), but we instead use two local three-qubit tomographies. We see that the artifacts are less severe.}
    \label{fig:mlef2}
\end{figure}

\begin{figure}[ht]
    \centering
    \includegraphics[width=0.7\linewidth]{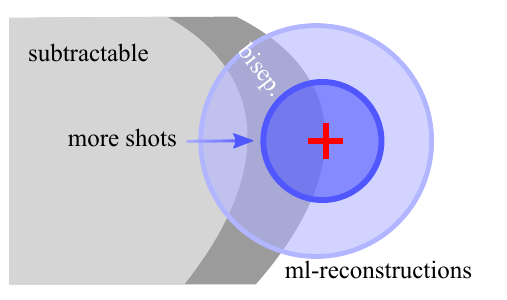}
    \caption{Visualization of reconstruction and sampling effect on testing of biseparability. Red cross marks the true state lying at the edge of the biseparable states set, depicted in dark-gray. The set of states that would pass the iterative subtraction is smaller and is depicted using light-gray area. With a limited shot budget the quantum state tomography predicts the state to be anywhere in the blue area. As we increase the shot budget, the blue area shrinks towards the true state. The excess $\delta q$ that we needed to add to the nominal noise level measures how much we had to push a reconstructed state inside the set to fit into the subtractable set.}
    \label{fig:mleff-diag}
\end{figure}

For our case of investigating biseparability of the state on six-qubit level we proceed as follows. We consider the proposed state with $q=0.295$ for which the theoretical matrix passes the iterative subtraction biseparability test. We split it into four combinations of entangled and noise terms which we sample to obtain tomograms for subsequent reconstruction. We then mix the reconstructed constituents according to the choice of $q$ between 0.25 and 1 and by binary search we find $q$ for which the state passes the test. This is repeated for 100 samples per choice of shot budget $s$. The total shot budget per one tomogram is $729s$. Fig.~\ref{fig:mlef2}(a) shows that under-sampled state tomography results in higher $q$ needed to pass the test. This observation is in agreement with the previous toy example in which under-sampling resulted in apparent false entanglement although the true state was a product state. This effect is visually represented in Fig.~\ref{fig:mleff-diag}.

In contrast, when we use the a priori knowledge of uncorrelated copies and run both the three-qubit tomographies locally and then assemble the density operator from its reconstructed subsystems, we see in panel~(b) that the severity of this artifact is reduced. The total shot budget per tomogram is $27s$. Sometimes the $q$ needed to pass the test is below the theoretical threshold $q = 0.279$. We interpret those cases as a reconstruction artifact in which the reconstructed state is more mixed than the original true state and as a result we do not need to add so much noise. Our experimental shot budget is equivalent to $s = 2^{13}$ shots per projection, with the total budget of $27s$ shots.

To provide an additional consistency check on the local-tomography approach, we analyzed a full six-qubit tomogram of copies one and two, acquired with $2^{12}$ shots per measurement setting and per prepared constituent state. The four ideal target constituents are
\begin{equation*}
  \hat{\mathcal{A}}^{\otimes 2},\quad
  \hat{\mathcal{A}} \otimes \frac{\hat{\mathbb{I}}}{8},\quad
  \frac{\hat{\mathbb{I}}}{8} \otimes \hat{\mathcal{A}},\quad \text{and}\quad
  \frac{\hat{\mathbb{I}}}{8} \otimes \frac{\hat{\mathbb{I}}}{8},
\end{equation*}
with $\hat{\mathcal{A}} = \frac{1}{8}\sum_{i=0}^{7}|a_i\rangle\langle a_i|$.

We reconstructed these constituents using six-qubit maximum-likelihood estimation and mixed them for $q=0.258$ with weights $(1-q)^2$, $q(1-q)$, $q(1-q)$, and $q^2$, respectively, to obtain $\hat{\rho}'_{12}$. We also extracted the corresponding three-qubit subtomograms to reconstruct the marginal constituents $\hat{\rho}'_1$ and $\hat{\rho}'_2$. Comparing the resulting product-state approximation against the full joint reconstruction, we found a Hilbert-Schmidt distance of the resulting mixtures $\|\hat{\rho}'_1 \otimes \hat{\rho}'_2 - \hat{\rho}'_{12}\|_2 = (170 \pm 4) \times 10^{-4}$ and an infidelity of $(43 \pm 2) \times 10^{-4}$. Uncertainties were obtained by bootstrapping the original tomograms with 250 resamples. Both the original reconstructed state and all bootstrapped samples passed the iterative subtraction test. After subtraction, the weight of the residuum $\hat{\zeta}$ was $\alpha = (89 \pm 2) \times 10^{-3}$, yielding a conservative lower bound on the radius of a Hilbert-Schmidt ball of biseparable states centered at the reconstructed state:
\begin{equation*}
  \|\hat{\Delta}\|_2 \le \alpha\left(\frac{1}{\sqrt{64 \cdot 63}} - \|\hat{\zeta} - \hat{\mathbb{I}}/64\|_2\right) = (2 \pm 1) \times 10^{-6}.
\end{equation*}
Unfortunately, this certified tolerance is several orders of magnitude smaller than the Hilbert-Schmidt distance between the full six-qubit reconstruction and its product-state approximation. The small value of $\|\hat{\Delta}\|_2$ arises because the subtraction algorithm terminates as soon as the residuum enters the separability ball around the maximally mixed state, leaving a margin $\|\hat{\Delta}\|_2/\alpha$ on the order of $10^{-5}$. Nevertheless, even though the discrepancy exceeds this conservative bound, all resampled density matrices passed the iterative subtraction test, whether reconstructed from the full six-qubit tomograms or assembled from local three-qubit tomograms under the product-state approximation. This outcome reflects the conservativeness of the fixed-decomposition bound. It considers that the entire perturbation $\hat{\Delta}$ is applied to the residuum $\hat{\zeta}$ while keeping the subtracted tail fixed, and it protects against the worst-case direction pushing $\hat{\zeta}$ radially out of the separability ball. By contrast, when the algorithm is re-run on the full and product reconstructions, the discrepancy acts on the state as a whole—allowing the decomposition to adapt.

The product-state approximation is further supported by comparing the log-likelihoods of the two reconstructions with respect to the original six-qubit tomograms, which differ only negligibly: the largest difference, approximately $0.2\sigma$, occurs for a constituent of weight $q(1-q)$ consisting of white noise on one copy and the entangled mixture on the other.

\end{document}